\documentclass[letterpaper, 10pt,conference]{ieeeconf}
\IEEEoverridecommandlockouts
\let\labelindent\relax

\usepackage{cite}
\usepackage{amsmath,amssymb,amsfonts}
\usepackage{algorithmic}
\usepackage{graphicx}
\usepackage{textcomp}
\usepackage{xcolor}
\usepackage{lipsum}
\usepackage{gensymb}
\usepackage{caption}
\usepackage{subcaption}
\usepackage{svg}
\usepackage{booktabs}
\usepackage{tabularx}
\usepackage{array}
\usepackage{siunitx}
\usepackage{enumitem}
\def\BibTeX{{\rm B\kern-.05em{\sc i\kern-.025em b}\kern-.08em
    T\kern-.1667em\lower.7ex\hbox{E}\kern-.125emX}}
\begin{document}

\title{\LARGE \bf A dataset of hand and head kinematics, eye-tracking, and task progress during tea preparation in VR}

\author{J. Rominger, A. Pourmo, J. Gaus, N. Russwinkel, P. Beckerle, and D. Haeufle
\thanks{JR, JG and DH are with the Hertie Institute for Clinical Brain Research and Center for Integrative Neuroscience, University of Tübingen, Germany.}
\thanks{JR, JG and DH are with the Center for Bionic Intelligence Tuebingen Stuttgart (BITS), Germany.}
\thanks{AP is with the Institute of Information and Communication Technologies, Electronics and Applied Mathematics (ICTEAM), Université catholique de Louvain}
\thanks{JG is with the International Max Planck Research School for Intelligent Systems (IMPRS-IS)}
\thanks{NR is with the Institute for information systems, University of Lübeck, Germany.}
\thanks{PB is with the Institute for Autonomous Systems and Mechatronics, FAU Erlangen-Nürnberg  \newline  E-mail: julius.rominger@uni-tuebingen.de}
}

\maketitle
\begin{abstract}

Understanding the interplay between head, hand, gaze, and scene is crucial for applications like intent detection, movement planning, and human-computer interaction. However, existing datasets often lack the multimodal depth or controlled environments needed for robust analysis. 
Here, we introduce TEAPOT, an open-source dataset capturing synchronized hand, head, gaze, and task tracking data from 45 participants performing a tea-making task in virtual reality (VR). Tea-making is an interesting task as it has a clear overall aim (make tea) with distinct required actions, but their order can vary and some are optional. Collected via a multi-center approach, TEAPOT leverages VR’s precise tracking to enable clear labeling of object-hand and object-gaze interactions, a novelty in multimodal datasets.
We demonstrate the dataset’s utility by training random forests to predict grasp intentions, showing that incorporating gaze and task state data improves prediction accuracy (F1-score). Beyond intent detection, TEAPOT supports research in movement planning, task planning in VR, hand-object interaction, and decision-making processes. By providing a rich, multimodal resource with rare modality combinations, TEAPOT fills a critical gap for data-driven studies in these domains.

\end{abstract}

\section{Introduction}
Since multimodal signals in general enable a higher prediction accuracy\cite{russel2022Review}, it is of utmost importance to collect and utilize extensive datasets, including as many information as possible. To increase the information gathered from the scene, the structure of a known task can be exploited to increase prediction accuracy. %

Activities of daily living (ADLs) such as making tea involve complex interactions between the hands, eyes, head, and scene, where the order of actions can vary despite a clear overall goal. Understanding these multimodal relationships is critical for applications such as assistive robotics, where predicting user intent enables more effective support. Previous work has demonstrated links between hand movement and head direction\cite{pelz2001coordination}, gaze\cite{pelz2001coordination, snyder2001, LAND20013559, emery2021openneeds}, and scene\cite{crawford2004, Johansson6917} context, suggesting that these signals can be leveraged to infer attention, predict motion, or even reconstruct gaze\cite{Li_2013_ICCV} from kinematic data. However, such predictions remain challenging\cite{stamenkovic2018postural, pelz2001coordination, Keshava2024LowDimensional} due to incomplete understanding of these interactions, particularly in structured but flexible tasks such as tea preparation, a typical example of an ADL \cite{land1999roles, rohrbach2019augmented}.

While existing datasets often focus on isolated modalities, such as human-object interaction \cite{bhatnagar2022behave} or gaze tracking \cite{sharma2023}, few combine motion, gaze, and task context in a unified framework\cite{tian2024gaze}. To our knowledge, no publicly available dataset captures the synchronized relationship between head, hand, gaze, and task progression during a structured ADL. This gap limits the development of algorithms for intent prediction, movement forecasting, and task optimization.

\begin{figure}
    \centering
    \includegraphics[width=1\linewidth]{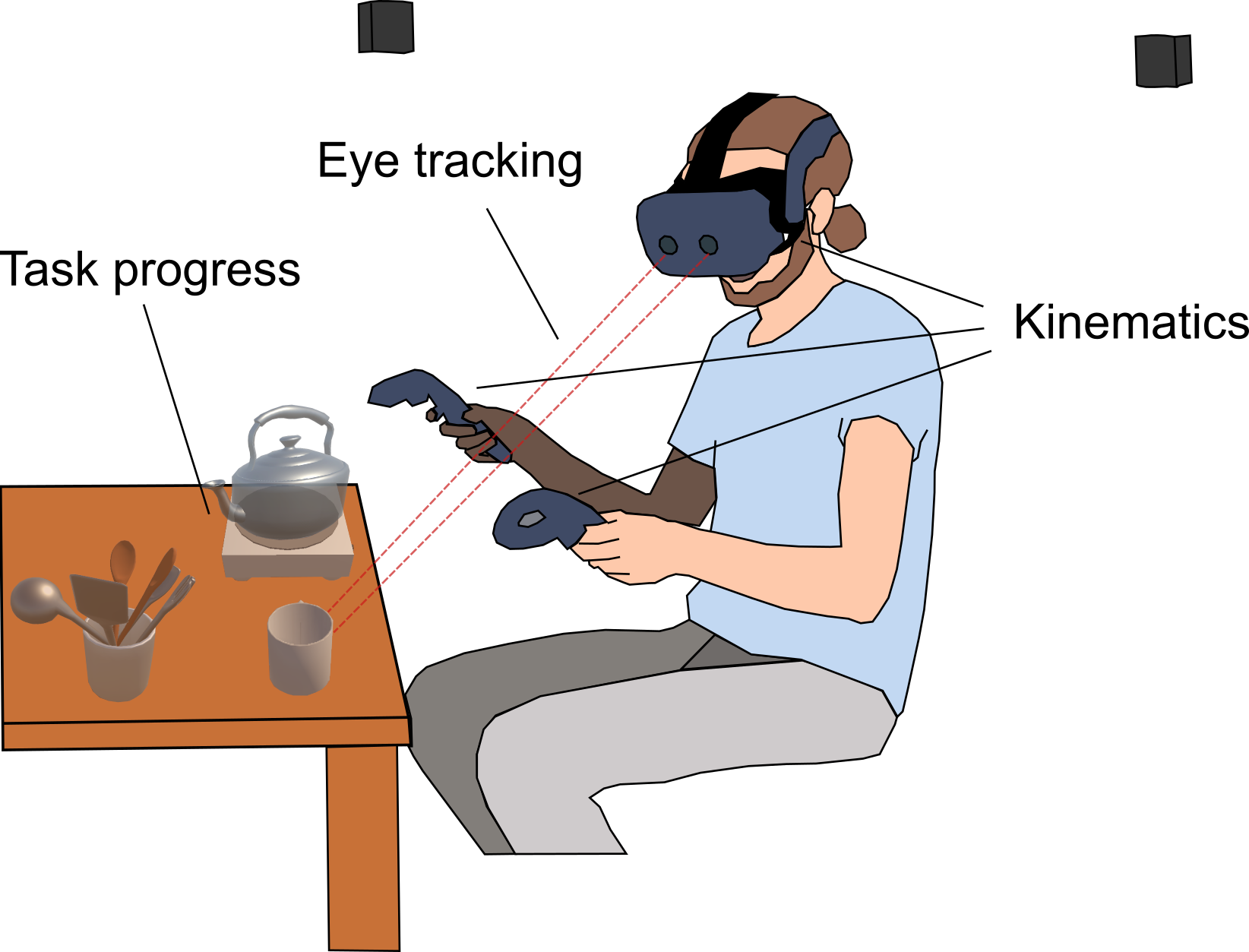}
    \caption{Recording setup (HTC Vive Eye Pro) and overview of the recorded data. Transparent objects were only existing in the virtual reality displayed to the participant, the virtual table was aligned with a real one. Hands were displayed as spheres in the virtual reality}
    \label{fig:fig1}
\end{figure}

To address this, we introduce the TEA Preparation Object-interaction dataseT (TEAPOT), a multimodal dataset comprising 6.6 million data points from 45 participants performing a tea-making task in virtual reality (VR). VR enables precise tracking of task progress and object interactions without manual video analysis. The general setup is shown in Figure \ref{fig:fig1}. We validate the dataset by training random forests to predict grasp intentions, demonstrating the added value of gaze and scene data. Beyond intent detection, TEAPOT’s synchronized modalities support research into movement planning, task variability, and comparisons between VR and real-world ADLs, while enabling the study of higher-level intentions beyond pure motor actions.
The dataset is provided in a raw version and a preprocessed version. Both versions can be downloaded here, together with the code for preprocessing and the demonstration example: https://doi.org/10.5281/zenodo.24713845 \cite{rominger_2026_24713845}

\section{Related work} \label{sec:relatedWork}
\subsection{User intention} \label{sec:userIntention}

User intention has been described to require a desire for an outcome and appropriate beliefs about how an action would lead to that outcome\cite{malle1997folk}. Also Pacherie et al. recognized that intentions are a crucial part of the action-relevant causal sequence\cite{pacherie_phenomenology_2008}. Therefore, in the following an intentional bodily movement will be referred to as action, while a movement itself is not necessarily intentional. 
Pacherie proposes a threefold distinction of user intent: distal intentions (D-intentions), proximal intentions (P-intentions), and motor intentions (M-intentions) \cite{pacherie_phenomenology_2008}. These intentions form a progressively more detailed plan of the action to be performed. They are not mutually exclusive time-wise and each consist of an upstream-phase in which they form, and a downstream phase once they are manifest.
During the formation of D-intentions, the end goal of the action is defined, and the internal, external, and global consistencies of the building blocks are checked. The end goal can be defined without specific knowledge of the situation; in this study it could be "Make a cup of tea in virtual reality". 
The P-intentions can inherit an action plan from the D-intention and anchor it in the situation. Therefore, the conceptual information obtained from the D-intentions needs to be merged with the perceptual information of the environment and the knowledge of the own motor abilities. P-intentions focus rather on the immediate goal, e.g., "I want to grab the mug", while D-intentions describe the overall goal. P-intentions have to ensure that the imagined actions become current through situational control of their unfolding. They are therefore tied to corresponding ongoing actions. and get deployed concurrently with it, it is subject to severe temporal constraints. These temporal constraints are of two kinds: cognitive and action-related. The cognitive constraint describes the amount of time that is necessary to integrate the situational information with the task goal, while the action-related constraint arises from the task itself. The speed of the tea making process is for example partially defined by the time that is needed to heat the water and steep the tea. 
Lastly, the M-intentions are needed to form a concrete action plan for moving. In this step, the fine details of the movement are planned with respect to the attributes of the object and the own biomechanical limits. An example regarding the tea-making task could be: "I will grab the mug at the handle and keep my arm straight". \newline
Pacherie describes the relationship between the different intentions the following way:
"D-intention may be said to trigger P-level processes providing them with an action plan that may still be mostly descriptive and abstract. The task of the P-level processes is then to anchor this action plan in the current situation and come up with a more detailed representation of the action tailored to the situation at hand. [...] Similarly, P-intentions trigger M-level processes providing them with a situated representation of the action, say a target at a certain location and a given action to be performed on that target. Their task is then to process information on that target and to come up with a sensorimotor representation of the action that sets its parameters." \cite{pacherie_phenomenology_2008} \newline
Although the examples above imply otherwise, the intentions do not need to be conscious and in some case not all kinds of intention need to be present: One can perform a movement based on M-intentions without knowing the end goal of the action defined by the D-intention. In some well-practiced actions a low P-intention is necessary, since little online-control is needed.

Normally the intent detection methods look at M-intentions, which happen in a very short time frame, just like grasping a tea cup. In order to investigate more complex forms of user intention as described above, it is important to record as many different signals as possible over the whole task.
Our dataset is especially suited to investigate the different levels of user intention due to the semi-structured nature of the tea making task. The D-intentions are given by the instructor (making a cup of tea), while the P- and M-intentions can be inferred from the recorded data and allow for investigation of decision making processes in the context of the scene.

\subsection{Similar Datasets and gap} %
Multiple datasets are publicly available that contain data that can be used to develop methods for intent detection. Because this is a broad field, not every dataset is comparable to our dataset. Many of them focus on social intent, for example in natural language (MIntRec\cite{Zhang2022MIntRec}, MIntRec2.0\cite{Zhang2024MIntRec2}, Bag-of-lies \cite{Gupta2019BagOfLies}, UE-HRI \cite{ben2017ue}) or in social media (Miko \cite{Lu2024Miko}). 

Datasets that contain motion capture data of head, hand and eyes are more comparable to the dataset we present here. They often are intended to be used for assistive devices like exoskeletons, prostheses, and orthoses. Many of them focus on locomotion or gesture recognition rather than on task-based activities. The datasets that include eye-tracking sometimes are task-based, like GazeBaseVR\cite{Lohr2022GazeBaseVR}, but the tasks are directed at the gaze itself\cite{brewer2024dataset}(e.g., looking at a certain object), and are not considered as part of an ADL. Investigating ADLs is relevant for understanding cognitive processes, sequential actions, and multimodal coordination. 
Previous studies suggest that there is a temporal and spatial relationship between eye movement, hand movement\cite{brouwer_functional_2021, LAND20013559, emery2021openneeds} and head movement\cite{vercher1994eye, Hadjidimitrakis2020Coupling}. 
Multiple datasets have been published that try to capture this multimodal relationship. Tab.~\ref{tab:SOTA} gives an overview of the datasets published so far, that include upper limb motion capture during the performance of ADLs. As far as the authors know, only few datasets have been published, that include both behavioral tracking and task progress annotation (see Tab.~\ref{tab:SOTA}).

\begin{table*}[t]
    \centering
    \newcommand{\twoline}[2]{\begin{tabular}[c]{@{}c@{}}#1\\#2\end{tabular}}
    \setlength{\tabcolsep}{4pt}
    \begin{tabular}{cccccccccc}
        \textbf{Dataset} & \textbf{Head} & \textbf{Hands} & \textbf{Gaze} & \textbf{Participants} & \textbf{\#Samples} & \textbf{Frequency} & \textbf{VR} & \textbf{Task} & \twoline{\textbf{Object}}{\textbf{annotations}} \\
        \hline
        SGaze\cite{hu_sgaze_2019} & Yes & No & Yes & 60 & $\sim$36k & 60Hz-200Hz & Yes & No task & No\\
        GIMO\cite{zheng_gimo_2022} & Yes & Yes & Yes & 11 & $\sim$129k & 96Hz & No & Misc. ADLs & No\\
        GazeBaseVR\cite{Lohr2022GazeBaseVR} & No & No & Yes & 407 & Unknown & 250Hz & Yes & Misc. eye movements & No\\
        3D ARM Gaze\cite{lento_3d-arm-gaze_2024} & Yes & Yes & Yes & 20 & $\sim$2.5M & 90Hz & Yes & Object placement & No\\
        GTEAGaze+\cite{li_delving_2015} & No & No & Yes & 6 & $\sim$770k & 24Hz & No & Meal preparation & No\\
        EGTEA\cite{li_eye_2018} & No & No & Yes & 32 & $\sim$2.5M & 24Hz & No & Meal preparation & No\\
        GazeInWild\cite{kothari_gaze--wild_2020} & Yes & No & Yes & 19 & $\sim$1M & 30Hz-120Hz & No & Misc. ADLs & No\\
        OpenNeeds\cite{emery2021openneeds} & Yes & Yes & Yes & 44 & $\sim$2M & 90Hz & Yes & Exploration & No \\
        GazeHOI\cite{tian2024gaze} & Yes & Yes & Yes & 10 & $\sim$3.2M & 30Hz-120Hz & No & Hand-object interaction & Yes\\
        \hline
        TEAPOT & Yes & Yes & Partially & 45 & $\sim$6.6M & 100Hz & Yes & Tea making & Yes\\
        \hline
    \end{tabular}
    \caption{Comparison of publicly available gaze-action datasets}
    \label{tab:SOTA}
\end{table*}

Many studies have been conducted that collected gaze data, recognizing its great potential \cite{brouwer_functional_2021, sharma2023, yan2022dataset, mathema2026comprehensive}. Far less studies have tried to make use of this potential by combining the gaze tracking with hand motion tracking to investigate the connection between gaze and arm motion. This could help understanding the patterns of movement planning, which could lead to improved treatment methods for neurologically impaired patients in the long run. Additionally, it could be possible to identify the movement intention of a person by analyzing their gaze, which provides assistive devices the necessary data to anticipate user movement.

Often, intention detection is performed with the goal of improving human computer interaction. This can be especially useful during software development design processes, because it can help to identify crucial parts of the software. If the software considers the intent of the user, this can significantly speed up the work performed with this software. %
This concept also applies to human robot interaction, a topic closely related to human computer interaction. Whenever a human needs to cooperate with a robot on a task, there needs to be an effective way to control the robot. This ensures that the robot is actually helpful and does not add effort to the task. A special case of human robot interaction is the field of assistive medical devices. The users of these devices are patients that sometimes don't have the capabilities to explicitly control these devices. An intuitive and fast intent based control could  benefit the assistive device\cite{russell2022towards} and increase comfort while using the device. To make this possible, different physiological signals can be used to detect the intention of the user \cite{beckerle2022}. To achieve the best possible accuracy and robustness to sensor dropout, a multi modal data capture is necessary\cite{russell2022towards}. Developing  machine learning techniques for intent detection with possible applications in assistive devices requires datasets of healthy participants as a template for the "desired" action execution. 

In the following, we will describe how we captured a multi-modal dataset of tea-making in VR, and we demonstrate the usefulness of the information contained in the task-state and eye-tracking data for the purpose of intent detection with a simple machine learning approach.

\section{Methods} %
Data from 45 participants were collected in a multi-center approach: 26 male and 19 female, aged 27.3 $\pm$ 2.9 years, of whom 39 reported to be right handed, 5 left handed, and 1 ambidextrous. 21 of the participants were recorded at FAU Erlangen and 24 at the University Heidelberg \footnote{Participants 1-12 and 34-45 were recorded at University Heidelberg. Participants 13-33 were recorded at FAU Erlangen.}. For the 24 participants from Heidelberg, the eye movement was tracked, while for the participants recruited in Erlangen it was not tracked. Each participant performed 21 trials (21 * 45 = 945) and in 13 cases the familiarization was restarted, so a total of 958 trials have been recorded. All participants had normal vision or wore contact lenses, which did not influence the eye-tracking. The participants were recruited from the graduate and doctoral student body of the universities and the personal networks of the researchers. They were blinded to the objectives of the study.

The participants were compensated with 10€ each in vouchers. Every participant signed an informed consent. The study was conducted based on a vote by the ethical committee of the medical faculty from FAU Erlangen (23-182-S) and following the ethical standards of the Declaration of Helsinki from 2013.

\subsection{Apparatus}
The commercially available "HTC Vive Pro Eye"-device (HTC Corporation, Taoyuan, Taiwan) was used for the experiment. It consists of two controllers and one head-mounted display, all of which are capable of 6-DOF motion tracking individually. The controllers have several buttons, allowing for individual input for each hand. The head-mounted display has Dual-OLED displays with a resolution of 1440 x 1600 (combined 2880 x 1600) pixels and a refresh rate of 90 Hz. The field of view is 110$\degree$, which aligns with the possible range of the eye-tracking area. Eye-tracking is performed by 2 infrared cameras up to 120Hz, each filming one eye, and has an accuracy of 0.5$\degree$-1.1$\degree$\cite{viveAccuracy}. The interpupilar distance is adjustable (60.7mm - 73.5mm) for the participant.

All experiments in Heidelberg were conducted on a personal computer running Windows 11, equipped with an AMD Ryzen 5 5600 processor (6 cores, 3.5 GHz) (Advanced Micro Devices, Inc., Santa Clara, USA), an NVIDIA GeForce RTX 3070 GPU (NVIDIA Corporation, Santa Clara, USA), and 16 GB of RAM.
Experiments in Erlangen ran on a high performance computer with a 13th Gen Intel(R) Core(TM) i7-13700 2.10 GHz CPU (Intel Corporation, Santa Clara, USA), NVIDIA RTX 3070 GPU and 32 GB of RAM.

\subsection{Software}
The virtual environment was created using Unity 3D (Unity Software Inc., Copenhagen, Denmark, version 2021.3.0f1). Together with the Vive SDK (HTC Corporation, Taoyuan, Taiwan) and SteamVR (Valve Corporation, Bellevue, Washington, US) the control of the "HTC Vive Pro Eye"-device was integrated. 
For eye-tracking, the software SRanipal (HTC Corporation, Taoyuan, Taiwan) was used. \newline

The screen-capture software Shadowplay (NVIDIA Corporation, Santa Clara, USA) was used during the experiments to record a video of the participants' view.

\subsection{Experimental protocol} \label{sec:expprotocol}
\begin{figure*}
    \centering
    \includegraphics[width=.75\linewidth]{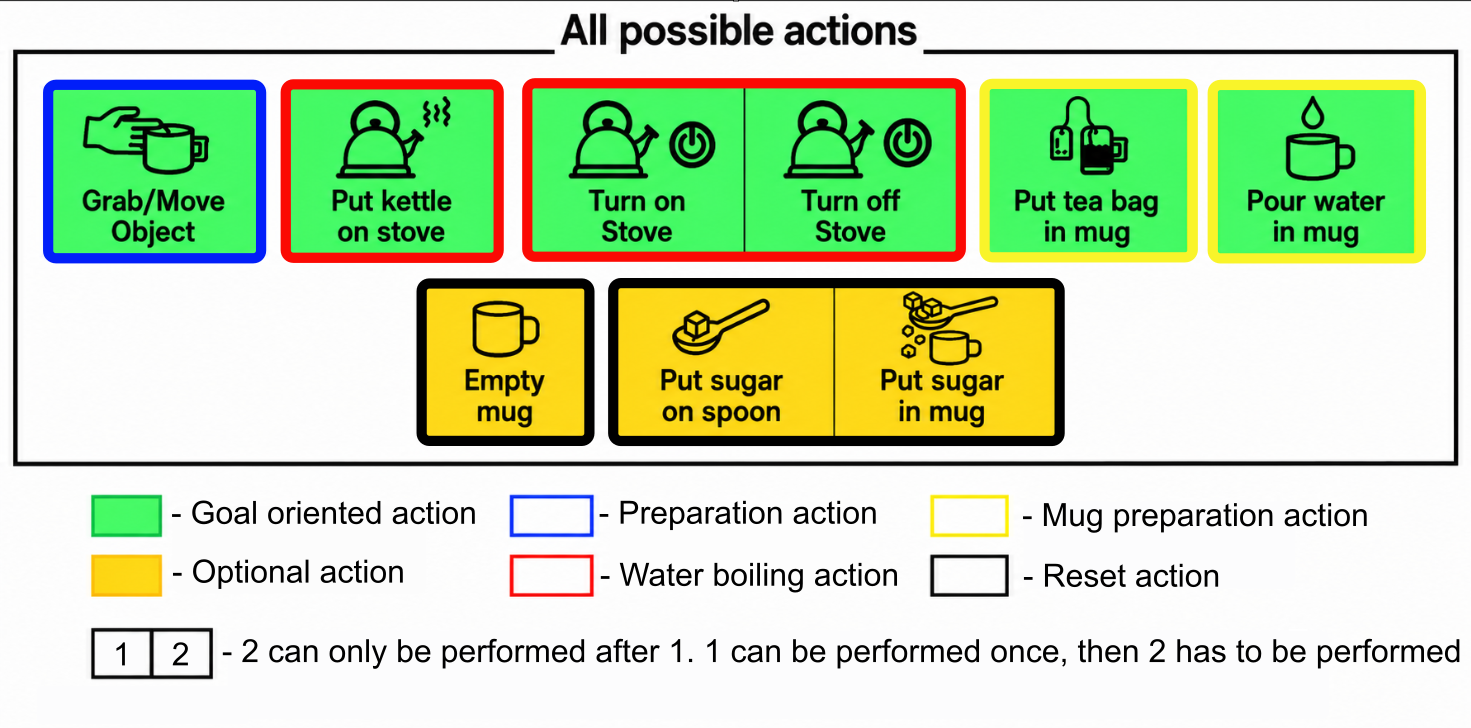}
    \caption{Possible actions to perform during the virtual tea making. Each block represents an action that can be performed in the virtual reality. The background color indicates whether it is necessary to perform this action in order to make the tea. The color of the border of each box classifies the action to a sub-goal of the tea making process.}
    \label{fig:taskflow}
\end{figure*}

For the measurements, the participants were seated in front of a normal table of approximately the same size as the one displayed in VR. Each participant was allowed to adjust the chair height and position to their liking, during the experiment they were allowed to roll the chair along the side of the table at which they were seated. This was necessary for participants, to reach the objects during the task. The experiments lasted between 45 to 60 minutes.  

\begin{figure*}
    \centering
    \begin{subfigure}[b]{0.49\linewidth}
        \centering
        \includegraphics[width=\linewidth]{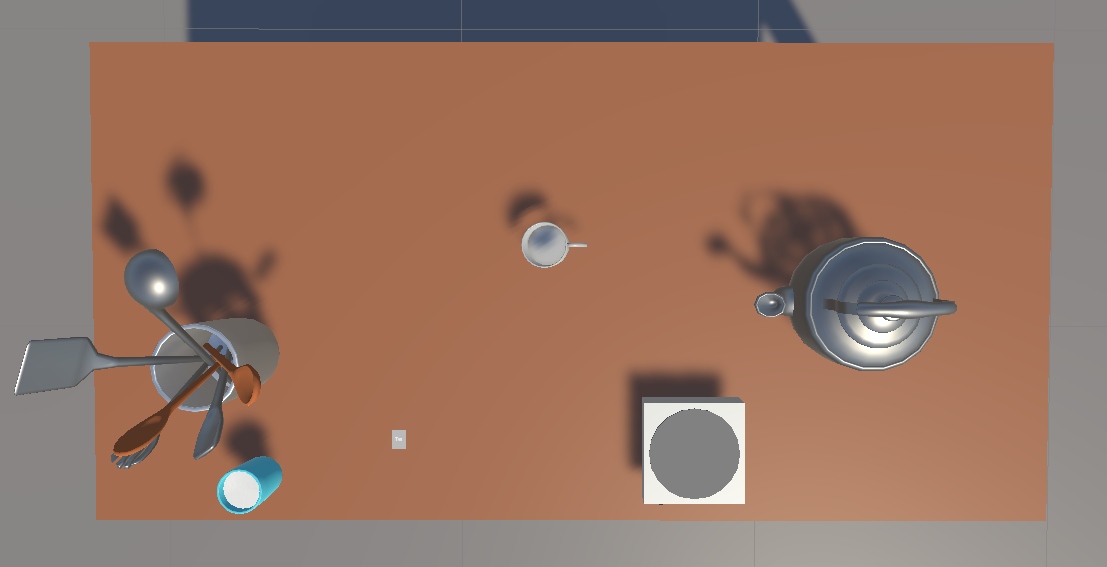}
        \caption{Simple 1 (S1)}
        \label{fig:Level1}
    \end{subfigure}
    \hfill
    \centering
    \begin{subfigure}[b]{0.49\linewidth}
        \centering
        \includegraphics[width=\linewidth]{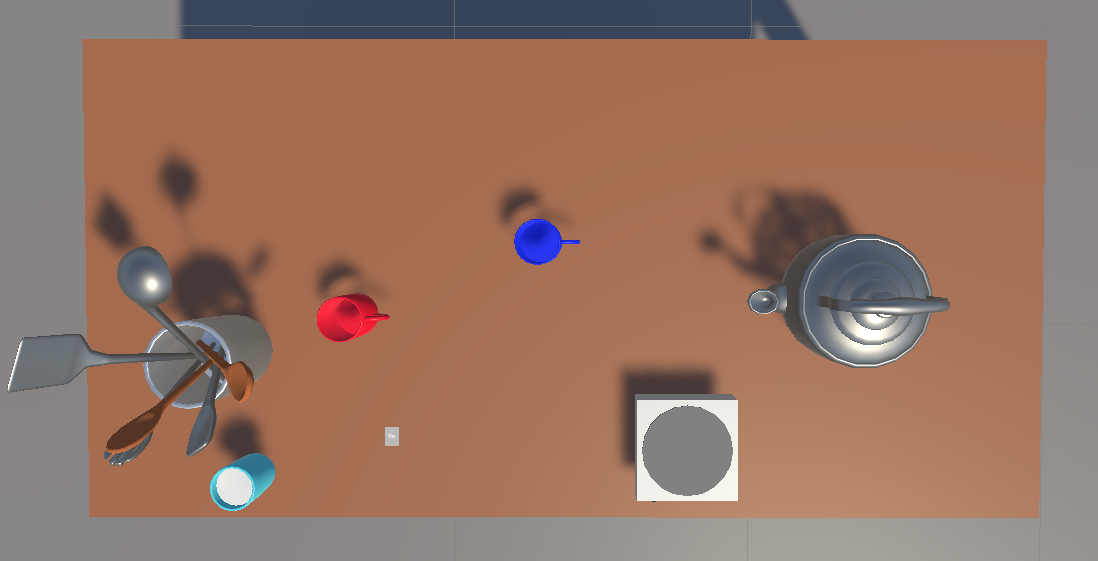}
        \caption{Simple 2 (S2)}
        \label{fig:Level2}
    \end{subfigure}
    \hfill
    \centering
    \begin{subfigure}[b]{0.49\linewidth}
        \centering
        \includegraphics[width=\linewidth]{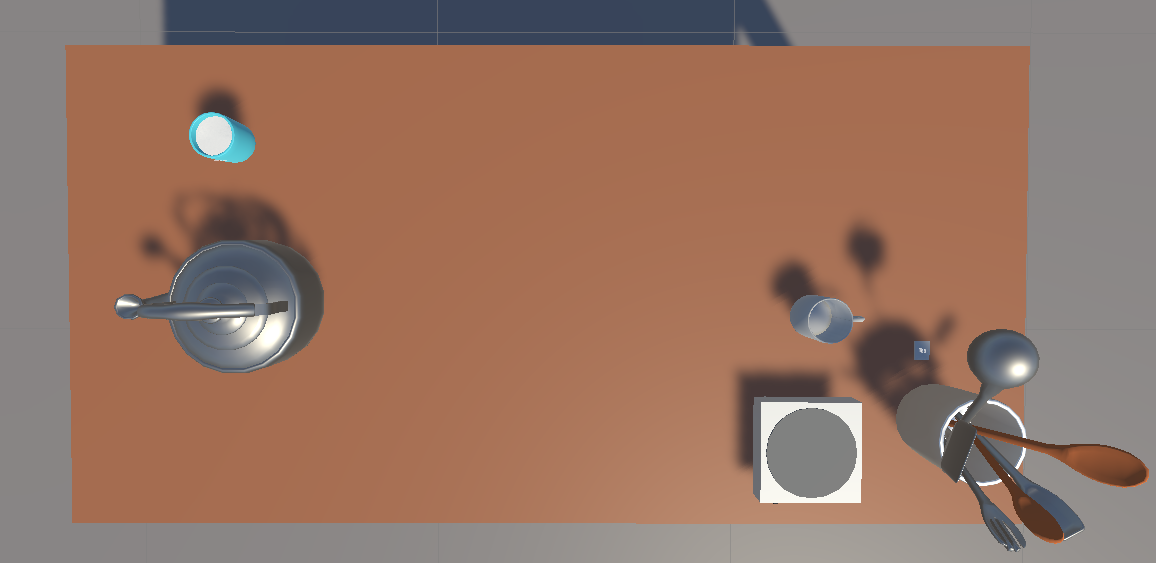}
        \caption{Complex 1 (C1)}
        \label{fig:Level3}
    \end{subfigure}
    \hfill
    \centering
     \begin{subfigure}[b]{0.49\linewidth}
        \centering
        \includegraphics[width=\linewidth]{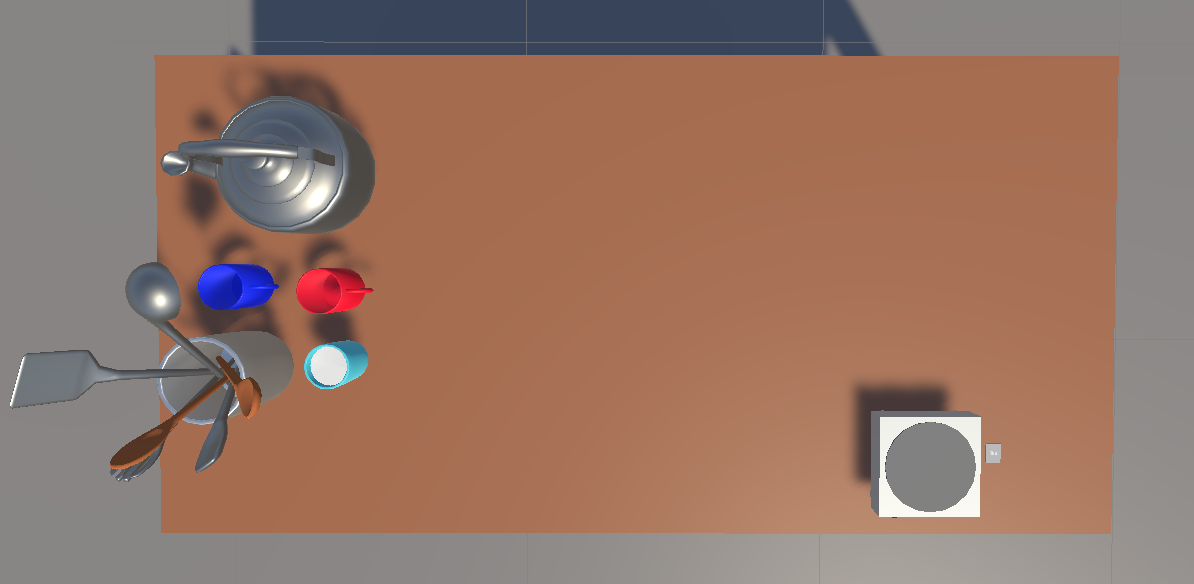}
        \caption{Complex 2 (C2)}
        \label{fig:Level4}
    \end{subfigure}
    \hfill
    \caption{Top view of the four different setups. The participant was sitting on the side of the table that is pointing down in the picture. In the complex scenarios c) and d) the positioning of the objects is supposed to be less intuitive to the user. In b) and d) there are 2 mugs each.}
    \label{fig:allLevels}
\end{figure*}

Four distinct virtual scenarios were created. In all four scenarios, a table with various objects was displayed in front of the user. The users had the task to use these objects to make a cup of tea in the virtual environment. The four scenarios can be divided into two "simple" and two "complex" levels. In the following, they will be referred to as S1, S2, C1 and C2, respectively.
The difficulties of the scenarios are varied by changing the localization of the objects: In the "simple" scenarios they are easy to see and to reach, while in the "complex" ones they are harder to find and more difficult to reach, e.g., by blocking the path between the user and other objects. Additionally, the experimenter told the participants to add sugar to the tea in the "complex" scenarios, while they could choose if they added sugar during the "simple" levels. \newline
The levels themselves differed by the amount of mugs they contain: S1 and C1 contained one white mug, while S2 and C2 contained one red and one blue mug, forcing the participant to decide between them. The collected data can be used to investigate the decision making process. C1 and C2 also differed in the positioning of the objects on the table to reduce adaption to a setup, as an attempt to increase the complexity. The setup of all levels can be seen in Figure \ref{fig:allLevels}.

In each scenario the participants could interact with most of the virtual objects in front of them: by pressing a button on the controller, they could grasp and move objects, only the electrical stove, the utensil holder and the table could not be grasped. When grasping the cutlery, only a single spoon was moved, in order to simplify the task. When an object was grasped the controller provided a short haptic feedback through vibration. The same haptic feedback was generated when a held object touched another object. \newline

Before the experiment started, each participant adjusted the interpupilar distance of the head-mounted display and calibrated the eye-tracking with a 5-point-calibration. Afterwards, they familiarized themselves with the system, the interaction with the various objects were also explained separately and it was required to make at least one (virtual) cup of tea before the familiarization ended. During this phase, data were already captured. For the rest of this paper, this will be referred to as "familiarization level". \newline
Then, the simple levels S1 and S2 had to be completed 5 times each in randomized order. The participants were instructed to make a cup of tea, but no further instructions were given. When the task was completed or failed (e.g. by dropping a virtual object that could not be retrieved), the experimenter started the next level. Afterwards the participant removed the head-mounted display to relax the eyes and answered the questionnaires described in section \ref{sec:Questionnaires}. \newline
The same procedure was repeated for the complex levels: start with eye-tracking calibration, completion of C1 and C2 5 times in randomized order and then answering of the same questionnaires, but this time with focus on the complex levels. In order to confirm the difference in difficulty of the levels, the participants were asked to complete the NASA-Task Load Index (NASA-TLX) \cite{hart2006nasa}. The result showed a significant increase in perceived load in the complex levels, which can be seen in Tab.~\ref{tab:Questionnaires}. \newline
During the break and after the experiment the experimenter asked the participants if they experienced any simulator sickness, which was negated by every participant at any time. \newline 
In order to collect data that serves as a negative example to a model, the participants were instructed to follow an unreasonable command once for each level (S1, S2, C1, C2), which led to them completing 4 unreasonable tasks in total, which will be referred to as "error levels". A list of all the possible commands can be found in Tab.~\ref{tab:commands}. \newline

\begin{table} 
    \centering
    \begin{tabular}{rl}
        Task name & Task description \\
        \hline \\ 
        Drop Object & Drop an object from at least 20 cm above the table \\
        Fill mug cold & Fill cold water into a mug \\
        Pour boiling water & Pour boiling water from the kettle onto the table \\   %
        Pour Cold water & Pour cold water from the kettle onto the table \\
        Spill boiling water & Spill boiling water or tea by rotating a filled mug \\
        Spill cold water & Spill cold water or tea by rotating a filled mug \\
        Touch hot stove & Touch the hot stove plate for at least 2 seconds
    \end{tabular}
    \caption{Unreasonable tasks}
    \label{tab:commands}
\end{table}

Making tea in the virtual environment required certain actions to be performed, while others were optional. The possible actions were depicted and classified in figure \ref{fig:taskflow}. The structure of the task was close to the one of a tea making process in the real world: The kettle had to be placed on the activated electrical stove. The stove needed 10 seconds to heat up completely, when the kettle was standing on the hot stove, steam particles indicated that the water was boiling after 10 seconds. When boiling water was poured into a mug with a tea bag, the tea started steeping. After 10 seconds, the tea was done, indicated by a gradual change in water color. Afterwards, the experimenter started the next level. While this process was necessary to brew a virtual cup of tea, the user had several options: The order of actions was up to the user; only the water needed to boil before pouring it into the cup, in order for the tea to steep. In addition, the user could use a wooden spoon from the utensil holder to add sugar to the mug, but this was not necessary to complete the process. Further options were the placement of objects after usage, and if the stove was turned off after the water started boiling. There was no penalty for unwanted or not goal-oriented behavior, like dropping objects, throwing objects or touching the hot stove plate. The structure of this process was visualized in Figure \ref{fig:taskflow}.
If something happened during the task, that made the objective unachievable, e.g. the kettle fell to the ground and could not be retrieved, this was noted in the xlsx-file of the participant and they were instructed to continue with the next trial. Out of the 959 total trials recorded, the tea was finished in 874 trials, which means that in 85 the tea was not finished. In 23 of these cases the tea was already brewing and the experimenter started the next level early.

\section{Data Record} \label{sec:dataRecord} %
\begin{figure}
    \centering
    \includegraphics[width=1\linewidth]{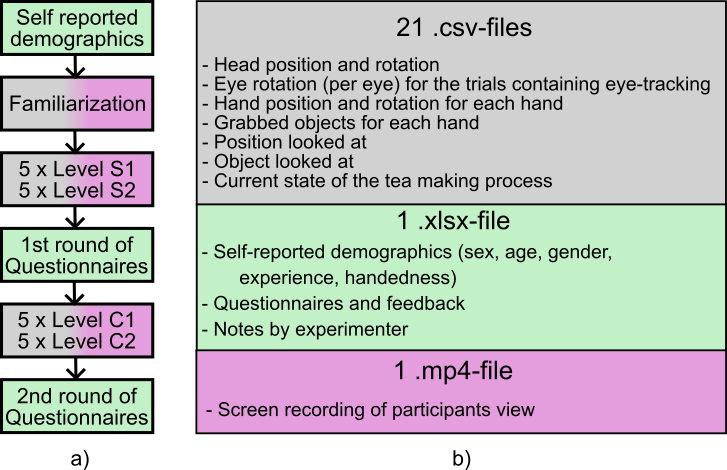}
    \caption{Visualization of data recording a) Shows the different phases of the experiments and what kind of data was recorded within them b) Shows the contents of recorded data}
    \label{fig:datarecords}
\end{figure}
This section describes the collected data and the formats in which they were stored. For each participant, several data files were created. Figure~\ref{fig:datarecords} shows what data were collected in which phase of the experiment and the organization and contents of the different files that were created for each participant.
The number and contents of the files can vary slightly for each participant, e.g. when the familiarization phase was restarted, both .csv-files were kept and the total number increased. Eye-tracking was only performed for the study population recorded in Heidelberg, for the other participants the respective values in the .csv-files are 0. Video data is only available for trials that contain eye-tracking. 
The data presented are a preprocessed version of the raw data recorded. A complete description the preprocessing performed on the raw data can be found in the Appendix (\ref{sec:preprocessing}).  

\subsection{CSV-Files} \label{sec:csv}
The main part of the dataset is captured in .csv-files. They contain the most information per trial and were automatically generated by the virtual environment. For the data that were tracked in .csv-files, the filename contains information regarding the time of recording, the participant and the level that was tracked. Each row in the file represents one data sample, which consists of 70 values. While figure \ref{fig:datarecords} shows which information is contained in the .csv-files, a detailed list can be found in the Appendix (Tab.~\ref{tab:detailsCSV}). \newline
Each rotation is given as component of a normalized quaternion. By the convention of Unity, the order of rotations is "YXZ". In the preprocessed dataset, we provide Euler angles around each axis of space. The "object looked at" is determined in two ways: Once, a precise ray is emitted from the virtual eyes of the participant, into the direction the participant is looking at. This showed to be less precise when small objects like the tea bag were focused, likely due to small inaccuracies in the eye-tracking. Therefore, a ray in the shape of a cylinder with a radius of 7cm was emitted from each eye, returning the first object it hit. Albeit less precise, this can more easily capture small objects. In the following, these approaches will be named "thin ray"- and "broad ray"-approach. \newline

During the experiments, the participants were facing the Z-direction of the virtual world and all data were captured in world-coordinates, at a framerate of 100 Hz. A total of 6,708,413 samples were collected, without the familiarization levels 5,775,617 and without familiarization and error levels, 4,360,718 samples remain. More information about familiarization and error levels can be found in section \ref{sec:expprotocol}.
In total, 45 participants each performed 21 trials - one for familiarization, and 5 for each of the levels S1, S2, C1, C2. In 13 cases the familiarization was restarted, due to some object falling to the ground and moving out of the range of the participant. A total of 958 trials have been recorded.
Additionally, eye-tracking was recorded in one of the two research sites, leading to 674 trials with gaze direction data, while 284 trials do not contain eye-tracking data. \newline

The preprocessed data has been imported into MATLAB (The MathWorks, Inc., Natick, Massachusetts) and stored as .mat-file. Each .mat file contains the data of one participant, so a total of 45 .mat-files were created. Information regarding the .mat-files can be found in section \ref{sec:matAppendix} in the appendix. Both, the .csv-files and the .mat-files are available in the dataset.

\subsection{XLSX-Files}
A separate excel-file was created for each participant, containing detailed information and feedback given by the participant.
The self-reported demographics of the participants, including age, sex, handedness and experience with similar tasks are stored in the xlsx-file (i.e., Microsoft Excel) alongside with the resulting scores of the questionnaires for simple and complex conditions. Additionally, feedback from the participant regarding the realism of the environment and system itself was captured there. The most common complaint was the unstable stand of the tea kettle on the stove, so no problems with the VR itself seem to be present. A detailed description of the participant specific .xlsx-file can be found in the Appendix in section \ref{sec:xlsxAppendix}. For convenience, the most important demographics and the results of the questionnaires of all participants were joined in a single .xlsx-file.

\subsection{Questionnaires} \label{sec:Questionnaires}
Three different questionnaires were answered by the participants, each investigating a different aspect of their experience. The answers were collected in the .xlsx-file
Each questionnaire was answered twice by the participant: once after the simple levels, and once after the complex ones.
Caspar investigated the sense of agency experienced by the participant during the experiment (i.e., the user's perceived ability to exert control in the VR) \cite{caspar_relationship_2015}. The original version refers to robotic hands and fingers. We replaced "robotic" by "virtual". Only the questions regarding the agency were used. Furthermore one question referring to the virtual fingers was removed for the experiment, since the virtual presentation of the hand was a sphere without fingers. The System Usability Scale (SUS)\cite{brooke1996sus} uses a Likert-scale to measure the perceived usability of the system, which could reveal potential problems the users had while using the VR. In the NASA Task Load Index (NASA-TLX), the physical and cognitive load of the user was measured. This questionnaire was included to check, whether the levels C1 and C2, which were designed to be more challenging, actually increased the task load for the participant. It could also be used, to check the task load as a reason for potential differences in performance, that could be found later on.
The questionnaires that were used are displayed in the Appendix in chapter \ref{sec:questionnairesAppendix}. The mean results in Tab.~\ref{tab:Questionnaires} show a significant increase in the results of the NASA TLX in the complex levels, indicating that the levels created a higher task loads than the simple ones. Results from Caspar show, that the perceived agency decreases in the complex levels - although the p-value of 0.0504 is above the threshold indicating significance (0.05), these results might be of interest.

\begin{table*}[htbp]
\centering
\caption{Mean results of the questionnaires and p-values of a two-sided paired t-test}
\label{tab:Questionnaires}
\begin{tabular}{lrrrrrr}
\toprule
& \multicolumn{2}{c}{Caspar} & \multicolumn{2}{c}{SUS} & \multicolumn{2}{c}{NASA TLX} \\
\cmidrule(lr){2-3} \cmidrule(lr){4-5} \cmidrule(lr){6-7}
& Simple & Complex & Simple & Complex & Simple & Complex \\
\midrule
Mean $\pm$ Std. Dev.
& 2.42 $\pm$ 0.51 & 2.29 $\pm$ 0.60
& 2.88 $\pm$ 0.24 & 2.93 $\pm$ 0.24
& 3.57 $\pm$ 1.32 & 4.57 $\pm$ 2.17\\

p-value two-sided t-test &
\multicolumn{2}{c}{0.0504} & 
\multicolumn{2}{c}{0.1336} & 
\multicolumn{2}{c}{0.0016} \\

\bottomrule
\end{tabular}
\end{table*}

\subsection{Video recordings}
Screen recordings of the view displayed to the participant have been done with the "Nvidia Shadowplay", a recording function that is available for Nvidia GeForce GPUs. The recordings are meant for verification purposes only, and to help understanding the context of the scene. Only for the participants recorded in Heidelberg screen recordings were captured. No preprocessing has been performed on them.

\section{Technical Validation}

The average framerate at which the datapoints were captured is 100.01Hz with a standard deviation of 0.5\%. However, the game engine was not always able to update the data quick enough for the next collected sample, therefore some datapoints are duplicates: in total 353487 frames are doubled, this is equal to $\sim$5.27\% of the total frames.
We assume, that this is likely caused by hardware limitations, which is supported by the fact, that the participants that were measured with the computationally expensive eye-tracking on average have $\sim$10675$\pm$4839 double frames, while the ones without eye-tracking do have $\sim$4633$\pm$3527 doubled dataframes on average. In the provided datasets, duplicates have been removed.
Probably due to the same reason, the eye-tracking has gaps of 1-3476 frames. The mean gap size is 14.82$\pm$10.61 frames. The mean max gap size per trial is 60.3$\pm$199.39 frames, the median max gap size per trial is 30 frames. A single trial on average lost 378.23$\pm$432.83 frames (and a median of 247 frames), which corresponds to 5.27\% of the average trial length of 7170.8 frames.

All data were tracked with one system, therefore all the different recordings are synchronized. The only exception to synchronization is the screen recording, that was handled with a separate software.

\begin{figure}
    \centering
    \includegraphics[width=1\linewidth]{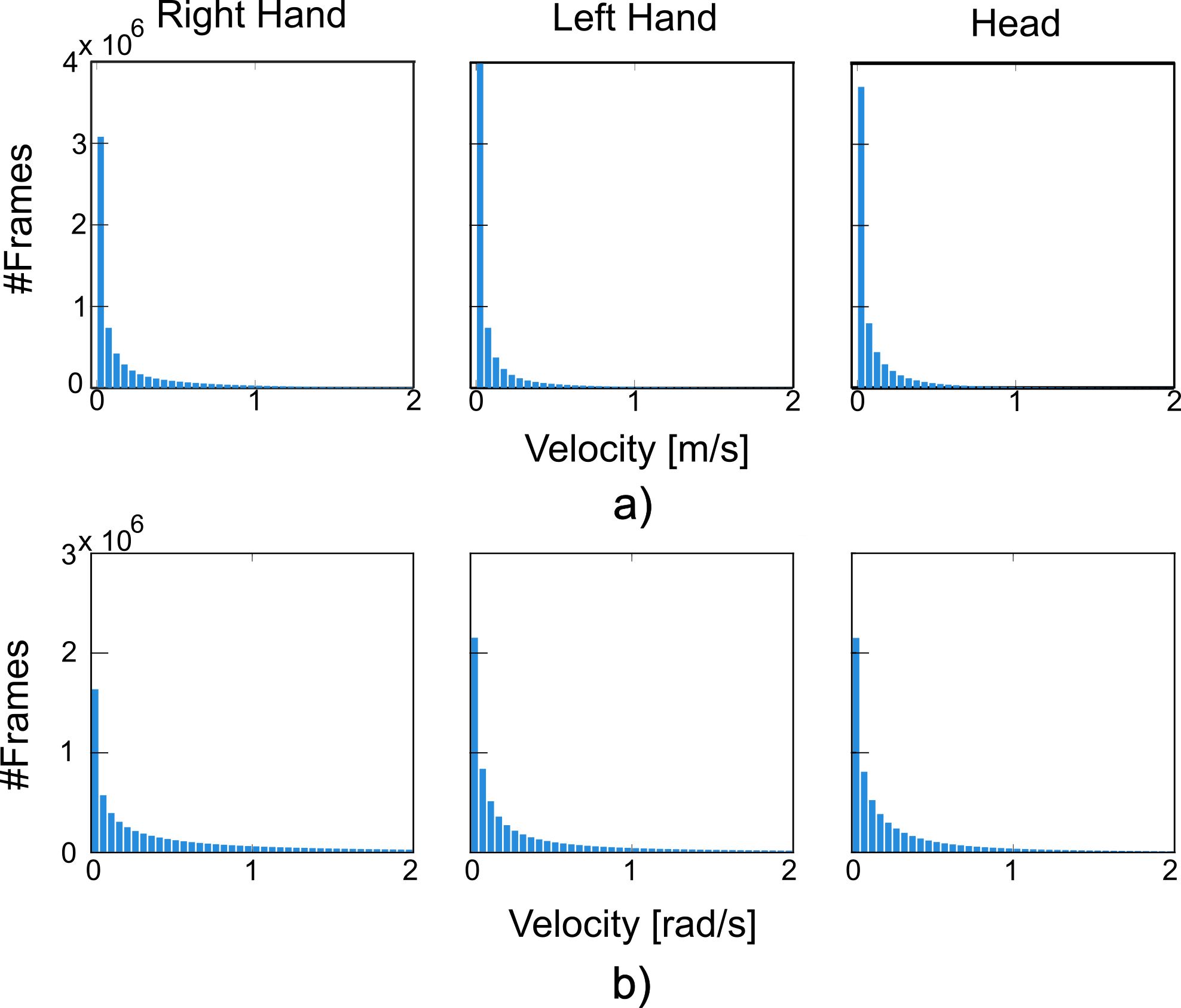}
    \caption{Histograms of movement velocities. a) shows the velocity in meters per second and b) shows the rotational velocity in radians per second}
    \label{fig:HistogramsVel}
\end{figure}

To test plausibility of the hand kinematics, we check the velocity of hand and head movement. During a normal reaching movement, the hand reaches a velocity of up to 1 meter per second (m/s)\cite{valevicius_characterization_2018}. Figure \ref{fig:HistogramsVel}a shows histograms of the velocities per frame for both hands and the head. For the left hand in 200584 frames a velocity higher than 1 m/s was measured, which corresponds to 2.9\% of the total frames. For the right hand 488101 frames were measured, that had a higher velocity than 1 m/s. This is 7.29\% of the total frames measured. We theorize that this higher number is due to the fact that most of the participants were right-handed and therefore the usage of their right hand is higher during the experiment.

To further test the plausibility of the kinematic data, the maximal distance between all positions of a trial was calculated for every trial. The size of the virtual table was 2m x 1m x 0.86m, therefore a maximal distance of more than 2m was considered erroneous. Out of the 674 trials, 33 (4.8\%) were found, in which this threshold was crossed. After manually checking these trials, it was concluded, that these distances came from single outliers within the trials, probably due to the fact that the participants sometimes held their hand (with the controller) underneath the real table in front of them, so that the cameras from the Vive system couldn't capture them anymore. After cross-checking the position results with the verlocity results, we found that in every single case the velocity of 1m/s was overcome by the hand which had a higher maximal positional distance than 2m, which was probably caused by the error in the measured hand position when the cameras lost track. In total, 15658 of the frames with a higher velocity than 1m/s can be accounted to these trials for the left hand (7.8\% of all frames with higher velocity) and 24298 frames to the right hand (4.9\%).

In order to check the plausibility of the rotational values measured, angular velocities were computed. According to Hernandez and Camarillo \cite{hernandez2019voluntary}, the head reaches rotational velocities of up to 25 rad/s. In the TEAPOT dataset, the rotational velocity of the head is above this threshold in 23109 frames, which corresponds to 0.36\% percent of all frames. While direct literature values for palm angular velocity are sparse, general human motion studies suggest that realistic hand orientation speeds during instrumental tasks fall within $\sim$1–6 rad/s. Our dataset aligns with these expectations, as it can be seen in Figure \ref{fig:HistogramsVel}b. The figure shows, that the rotational velocity is close to zero in most of the frames, indicating that there was almost no rotation during these frames. The rotational velocity of the right hand is smaller than 1 rad/s in 75.57\% of the frames and smaller than 6 rad/s in 96.99\% of the frames. For the left hand the values are 86.50\% and 98.63\%, respectively. This means, that the right hands reach higher rotational velocities more often, which we believe is due to the fact, that most of the participants were right-handed. 
The velocity profile of 1-6 rad/s can not clearly be seen in our data. We assume, that that this is due to the fact, that we also tracked resting phases of the hands. Also, other studies have shown that participants show differing behavior in VR environments compared to the real world \cite{chung_comparison_2024}.

Overall, the technical validation shows that the data falls within typical human limits regarding the movement of head, hands and eyes, according to previous literature. However, outliers and limitations as listed in the next section need to be considered. 

\section{Usage Considerations}
This dataset is a step towards understanding the relationship between head, hand, gaze, and scene data. Typical use cases are the analyses of different human behavior. With the data, human-object interactions can be studied, either within the context of the environment and the task, or outside of it. In a broader approach, it is possible to research human actions in VR and compare the movements with other datasets that were captured outside of a virtual reality. The dataset offers the opportunity to investigate hand-object interaction, since it was possible to "grasp" objects in the VR without considering the hand configuration, simply by pressing a button. Additionally, cognitive models can be created with the data which model the human decision making process. Due to the semi-structured nature of the tea making task, state dependent sequence models like Markov chains can be created. With the part of the dataset that contains eye tracking, gaze behavior of humans in task structures can be studied. %
Ultimately, we see the major benefit of the data for studying the relationship between gaze and movement intention, also with the possibility for predicting gaze from the head-hand coordination \cite{Hu2025_HOIGaze}. \newline%

For any analysis, it is recommended to preprocess the raw data. Since the system was re-calibrated inbetween every participant, the spatial origin of the recorded area probably differs slightly. This does not effect the recorded coordinates in the .csv-files, because they were taken from the virtual environment, but it might slightly change the origin position of the head and the hands. This should not cause any problems, because the participants were allowed to move freely along their side of the table, so they could adopt their favorite position in any trial. We also did not account for the height of a participant: The table was always displayed at the same height relative to the outside world, and not relative to the head position of the user. This lead to the fact, that taller participants had to look down onto the table with a steeper angle. The height of the participants is not included in the dataset.

The dataset contains certain limitations. Although tea making is an activity of daily living with low complexity, we had to slightly change the task in the virtual environment to simplify the process. In the real world, it can take several minutes for the water to heat up and for the tea to steep, which would have lead to large time amounts of inactivity in the participants, which is why the time for these processes was set to 10 seconds each. There were other aspects of tea making, that could not be simulated in the dataset due to the limitations of VR and it's human-computer interaction capabilities, reducing the level of realism of the task. Most significant was probably the absence of haptic feedback, gravity feedback and thermal feedback. This could have lead to unrealistic behaviors, like reaching through objects or grasping hot objects directly instead of using the handle. Also other aspects of the real world were not resembled in the VR, like the optical resolution of the environment or the variance of objects, e.g. different mugs, kettles, spoons, additions. A perfect example of this was the feedback of one participant, who was searching for milk to put in the tea, since it was part of their usual tea-routine, but the VR did not offer this possibility.
Apart from that, there are limitations regarding the completeness of the data. Eye-tracking was only performed for approximately half the participants, which limits the usability of the dataset for the eye-tracking research community. Another factor limiting this usability is the framerate of the eye-tracking. While 100Hz is high enough for many applications, some researchers might need a higher framerate, especially if they want to study saccades.

\subsection{Data preprocessing}
Additionally to the raw data, we provide a preprocessed dataset in which many of the limitations mentioned above are addressed. A detailed list of changes can be found in the Appendix (\ref{sec:preprocessing}): The changes include, but are not limited to: the removal of empty or duplicate rows, the correction of typos and the conversion of quaternions to Euler angles.

\section{Data Availability}
The data structure of the available dataset is the following
\begin{itemize}[label=--]
    \item TEAPOT
    \begin{itemize}[label=--]
        \item Code
        \item DataPreprocessed
        \begin{itemize}[label=--]
            \item Matlab
            \item subjectDataCleanedImproved
        \end{itemize}
        \item DataRaw
        \item ParticipantInformation
        \item Videos
        \item README.md
    \end{itemize}
\end{itemize}
The file "README.md" contains further descriptions on how the dataset is organized and how to use the preprocessing code. Further information regarding the code can be found in \ref{sec:codeAvailability}.
The other folders listed (DataRaw, DataPreprocessed/Matlab, DataPreprocessed/subjectDataCleanedImproved, ParticipantInformation, Videos) each contain subfolders with a participant number (001-045), containing the corresponding information described in \ref{sec:dataRecord}. DataRaw and DataPreprocessed/subjectDataCleanedImproved contain csv files, DataPreprocessed/Matlab contains mat-files. ParticipantInformation contains th exlsx files, which store the demographic information, comments from the experimenter and results of the questionnaires. The Videos folder only contains subfolders for the participants recorded in Heidelberg, because no screen recordings were performed in Erlangen.

\subsection{Code availability} \label{sec:codeAvailability}
The code for the virtual environment can be requested via email (julius.rominger@uni-tuebingen.de). The code provided together with the dataset is split three-ways:
\begin{itemize}[label=--]
    \item ConversionToMatlab
    \item DemonstrationExample
    \item Preprocessing
\end{itemize}
The Preprocessing folder contains the python files used for preprocessing the files, which is described more detailed in section~\ref{sec:preprocessing}. The ConversionToMatlab folder contains a matlab-script, that reads in all csv files of a subject and transforms it into a single mat-file, containing all information. The DemonstrationExample code contains a small python example of how to use the dataset, by training a random forest that can predict whether an object will be grasped once the subject looks at it.

\section{Demonstration example} \label{sec:demonstration} %

A set of random forests was trained to predict proximal intentions as described in section \ref{sec:userIntention}, specifically, whether a person wants to pick up an object they looked at, to demonstrate the utility of our dataset.  Simple models were chosen on purpose, to demonstrate that the changes seen in the results stem from the data rather than the structure of the model. The different random forests varied in the input data provided for training. Input data during the training of the random forest consisted of different combinations of the head rotation around the X,Y and Z axes, the "thin ray" approach gaze position (i.e., the coordinates of the position where the gaze hits the virtual world, for more information see \ref{tab:detailsCSV}), the focused object and the current state of the task. 
Further approaches that address more complex forms of intentions (proximal or distal) could be investigated with this rich dataset, but are outside the scope of this dataset paper and left for future work.
The gaze-based metrics used for the training were taken from the left eye only, for simplicity. Since most human eye movements are conjugate (i.e., they move in parallel)\cite{Westheimer1956Eye} and because the random forests are only meant to demonstrate the potential of the dataset, we accepted this simplification. \newline
Due to the use of eye-tracking in the training data, the demonstration example were only trained with the participants for whom eye-tracking data were recorded, to ensure comparability between all models. However, future models can be trained without eye-tracking, focusing on the structure of the task-based action sequences and therefore utilizing the full potential of the dataset. The random forests were trained in python 3.11 with the "sklearn"-library.

\begin{table*}[t]
    \centering
    \small
    \begin{tabularx}{\textwidth}{l X c c c c}
        \toprule
        \textbf{Random forest} & \textbf{Input data} & \textbf{Accuracy} & \textbf{Precision} & \textbf{Recall} & \textbf{F1-score} \\
        \midrule
        Baseline & -- & 0.8583 & 0.0000 & 0.0000 & 0.0000 \\
        
        Object only & Focused object & 0.6946 & 0.3136 & 0.9718 & 0.4741 \\
        
        Object and state & Focused object, Game state 
        & 0.7756 $\pm$ 0.0002 
        & 0.3788 $\pm$ 0.0002 
        & 0.9128 $\pm$ 0.0000 
        & 0.5354 $\pm$ 0.0002 \\
        
        Full without state & Focused object, Head rotation, Gaze position 
        & 0.9098 $\pm$ 0.0007 
        & 0.7108 $\pm$ 0.0034 
        & 0.6124 $\pm$ 0.0039 
        & 0.6579 $\pm$ 0.0027 \\
        
        Full without eye data & Focused object, Head rotation, Game state 
        & 0.8857 $\pm$ 0.0010 
        & 0.6110 $\pm$ 0.0041 
        & 0.5309 $\pm$ 0.0043 
        & 0.5681 $\pm$ 0.0037 \\
        
        Full & Focused object, Head rotation, Game state, Gaze position 
        & 0.9255 $\pm$ 0.0011 
        & 0.7689 $\pm$ 0.0046 
        & 0.6783 $\pm$ 0.0050 
        & 0.7208 $\pm$ 0.0042 \\
        \bottomrule
    \end{tabularx}
    \caption{Comparison of random forests trained with different input features. More details regarding the input data are shown in Table \ref{tab:trainingSetsRF} in the Appendix.}
    \label{tab:demonstrationres}
\end{table*}

For training of the random forests, a fixation metric was extracted from the data. First, the unused data columns (e.g., hand position, task progress, etc.) and the participants without eye-tracking were removed from the dataset. Afterwards, every instance was extracted in which the participant focused on an object with the eyes, i.e., looked at it. If the focused object was grasped in the 1.5 seconds following the initial fixation, the instance was marked as a "fixation-to-grasp"-event. If the participant did not look at the object for at least 1.5 seconds, the next look at it was counted as new fixation on the object. A total of 21036 fixations was found in the "thin ray" data, of which 2980 resulted in grasping the object.	 %
In the next step, the data were divided into a training dataset (75\%) and a test dataset (25\%). All random forests were trained with the same data split.\newline

Five random forests were trained with different input data, which is detailed in the Appendix (Table \ref{tab:trainingSetsRF}). For all random forests, 1000 random trees were trained. The minimum number of samples for a split during training was 4 and the minimum number of samples per leaf was 2, no limit for maximum depth of the random forests was imposed. To ensure the reliability of the prediction, each random forest was trained ten times with different random seeds. The small standard deviation between the different scores indicates that the changes observed between random forests with different input data are the result of the data itself rather than the model. For comparison, a standard classifier was created, which always predicts the most frequent outcome. In this case, the baseline classifier always predicts that the participant does not grasp the object.
Table \ref{tab:demonstrationres} shows an overview and the mean performances of all random forests. 
A common way to measure the performance of machine learning models is the accuracy score, which represents the percentage of correct predictions. In these random forests, the output tries to predict, whether the participant grasps an object in the 1.5 seconds after the initial time it was looked at. Models that are trained on unbalanced datasets can exhibit high accuracy scores without having actually learned something, just by guessing the most common answer. This problem is known as accuracy paradox and can be seen in the baseline model, which has an accuracy of 85.8\% although it always returns the same answer. Therefore, additionally the precision, recall, and f1-score are shown. The precision gives the accuracy of positive predictions and the recall describes the ability of a classification model to identify all relevant instances of a positive class. The f1-score is the harmonic mean of precision and recall. These metrics are the metrics most commonly used for machine learning classifiers. The scores were computed with the formulas (1)-(4).

\begin{equation}
\text{Accuracy} = \frac{TP+TN}{TP+TN+FP+FN}
\end{equation}
\begin{equation}
\text{Precision} = \frac{TP}{TP+FN}
\end{equation}
\begin{equation}
\text{Recall} = \frac{TP}{TP+FN}
\end{equation}
\begin{equation}
\text{F1-Score} = \frac{\text{Precision} \cdot \text{Recall}}{\text{Precision} + \text{Recall}}
\end{equation}

Especially, the f1-score is useful for unbalanced datasets \cite{MLMetrics}.
Table \ref{tab:demonstrationres} shows an increase in the mean f1-score between the "Object only" and the "Object and state" random forests. The $\Delta$f1 between the means is 0.0613 %
and therefore much higher than the standard deviation of the f1-score in either of the models. Furthermore, the difference between the f1-score means, $\Delta$f1, of the "Full" and the "Full without state" is %
0.0629, which also indicates an increase of the prediction performance outside of the standard deviation, caused by the information over the current state of the virtual environment. This implies that the state-variables contain information that is valuable for intent prediction systems. We do not claim to utilize this information in an optimal way, but aim to demonstrate their potential. Similarly, the f1-score increases when eye-tracking data is added to the random forest. This is most clearly shown in the $\Delta$f1 between the "Full without eye data" and the "Full" random forests, whose value of %
0.1527 is also not explainable by the standard deviation. 
From this demonstration example, we conclude that the data included in TEAPOT contains information that can be used to predict user intent. The task-state data and the eye-tracking data both add information to the dataset that improves the prediction results. In our opinion, this indicates that the combination of head, hand, gaze and task data can lead to better prediction performances than other datasets can provide. %

\section{Conclusion and future work}
We presented TEAPOT, a new dataset combining the data of gaze, 3 dimensional head- and hand motion and interactions in VR during a sequential task resembling an activity of daily living - tea-making. This dataset is unique due to its high amount of 6.6 million datapoints and suited to investigate different levels of intentions due to the task structure and tracking of task progress. With the collected dataset, we demonstrated the feasibility of the data for motion intention detection and we anticipate that it can be used for models with even higher effectiveness. While we only used head rotation, eye-tracking and task progress information, future work can incorporate grasping information and position tracking of the hands. It could also be investigated whether the more accurate "thin-ray" approach for eye tracking or the more noise resistant "broad ray" approach generates data which are more useful for intent prediction. Additionally, the prediction accuracy can be increased by building more sophisticated models. Besides the proposed applications, the dataset can also benefit other studies, e.g., cognitive models that can aim to explain decision making processes during ADLs or the usability of eye-tracking in VR.
We anticipate that our dataset will help to develop robust algorithms for user intention prediction in activities of daily living with possible applications in robotic assistive devices.

The dataset follows the FAIR principles and is available under a CC-BY 4.0 license at https://doi.org/10.5281/zenodo.24713845\cite{rominger_2026_24713845}.

\section{Acknowledgements}
This research was supported by the Volkswagen Foundation (Az. 9B 007).
The authors thank Nora Castner for help with Eye Tracking metrics / validation.
The authors thank Chenxu Hao for her help conceptualizing and preparing this project.

\bibliography{Bib.bib}
\bibliographystyle{IEEEtran}

\onecolumn
\section{Appendix}

\subsection{Preprocessing} \label{sec:preprocessing}
The raw data files contained certain information, that was preprocessed for the sake of simplicity and usability of the dataset. The changes were performed in two steps, cleaning and reconstructing. The cleaning was used to address typos and faulty data recordings, where data were missing. The python scripts used for this purpose are uploaded together with the data. All essential changes in parameter descriptions are listed in Tab.~\ref{tab:detailsCSVpreprocessed}. 

\subsubsection{\textbf{Cleaning}} %
\begin{itemize}
  \item Header corrections. The column names of the first recording were corrected and used as the header for all files:
  \begin{itemize}
    \item The missing separator between \texttt{RightHandTouchesStovePlate} and \texttt{StoveStatus} was inserted, which split the merged column name into two.
    \item In earlier recordings, the second of two columns both named \texttt{LeftHandPositionX} was renamed to \texttt{LeftHandPositionY}.
    \item Whitespace after the separators was removed from the column names.
  \end{itemize}
  \item Decimal separator: Decimal commas were replaced by decimal points.
  \item Source file: A column \texttt{SourceFile} containing the original file name was added.
  \item Empty columns: Columns containing no values at all were removed.
  \item Incomplete rows: Rows with at least one missing value were removed.
  \item Duplicates: Rows identical in every column, including the time stamp, were removed.
  \item File names: Files were renamed to \texttt{<subject>\_<level>\_<error>\_<time>}: the subject ID was zero-padded to three digits, and the session number and recording date were dropped.
\end{itemize}

In the second step, the data were adapted to be more usable and missing data were reconstructed. Due to an error in the code, only one mug was tracked in the levels 2 and 4 (the blue one). The task state was also only changed, if this mug was used by the participant. Using the hand and object data, we could reconstruct whether the red mug was used for task completion, based on the rules mentioned below. The conditions for changing the task states are the same as for both mugs. Additionally, calibration offsets in the positions were estimated and removed, by using known object coordinates. This aligns all coordinate systems between subjects. Last, rotations were recorded as X-, Y- and Z-components of a normalized quaternion. For easier use, they were transformed into Euler angles. 

\subsubsection{\textbf{Reconstruction}} %
\begin{itemize}
  \item Global coordinates: The recorded positions contained a calibration offset that differed between trials. This offset was estimated as the difference between the kettle position at its first grasp and its known initial position in the respective level, and was subtracted from all position variables (gaze hit points of the ray cast and the sphere cast, eye positions, hand positions and the positions of grasped objects). Values of exactly zero, which indicate missing tracking, were not shifted.
  \item Gaze without a hit: If the gaze ray or sphere cast hit no object, the recording contains the placeholder $(0, -100, 0)$. These placeholders were replaced by missing values (NaN).
  \item Rotations: Head and hand rotations had been recorded as the $x$, $y$ and $z$ components of a unit quaternion without the $w$ component. The missing component was reconstructed as $w = \sqrt{1 - x^2 - y^2 - z^2}$, using the non-negative solution, and the quaternion was converted to Euler angles in degrees. Rotations of exactly $(0, 0, 0)$ (no tracking) were kept unchanged.
  \item Second mug (Levels 2 and 4): The recorded task states refer only to the first mug, so the states of the second (red) mug were reconstructed from the hand and object data. The following columns were added:
  \begin{itemize}
    \item \texttt{RedMugPositionX/Y/Z}: The mug's initial position, updated whenever the mug is grasped.
    \item \texttt{TeaBagInMug2}: The tea bag is released within \SI{0.25}{\meter} of the mug.
    \item \texttt{IsWaterInCup2}: The grasped kettle is above the mug, within \SI{0.3}{\meter} horizontally, and rotated by at least \SI{30}{\degree} relative to its orientation at grasp. The water counts as hot if \texttt{WaterIsCooking} is true at that moment.
    \item \texttt{TeaIsBrewing2}: Hot water and the tea bag are both in the mug.
    \item \texttt{TeaIsDone2}: \SI{10}{\second} after brewing started.
    \item \texttt{SugarInCup2}: \texttt{SugarOnSpoon} changes from true to false.
  \end{itemize}
  If the grasped mug is tilted by \SI{100}{\degree} or more about its $x$ or $z$ axis, the contents are "spilled" and all of its states are reset.
\end{itemize}

\subsection{CSV-file structure} \label{sec:csvAppendix}
The name of every data file has the following pattern: \newline
\textit{ParticipantID + "\_Level" + level name + "\_Error" + error name + \_ Time of recording} \newline
With this pattern, a data file recorded with participant 001 at 3pm of Level 1 without any error task would be named: "001\_Level1\_ErrorNONE\_15\_00\_00". \newline
The file itself consists of one header and a varying number of data rows. Tab.~\ref{tab:detailsCSV} describes the data, based on the structure of the header.

\begin{table}
    \centering
    \begin{tabular}{c|l}
        \textbf{Variable name} & \textbf{Description}\\
        \hline
        Unity time & Time measured by the game engine in seconds \\
        LeftEyeGazeDirectionGlobalX & The x-direction in which the left eye of the user is looking in global coordinates of the game engine \\
        LeftEyeGazeDirectionGlobalY & The y-direction in which the left eye of the user is looking in global coordinates of the game engine\\
        LeftEyeGazeDirectionGlobalZ & The z-direction in which the left eye of the user is looking in global coordinates of the game engine\\
        RightEyeGazeDirectionGlobalX & The x-direction in which the right eye of the user is looking in global coordinates of the game engine \\
        RightEyeGazeDirectionGlobalY & The y-direction in which the right eye of the user is looking in global coordinates of the game engine \\
        RightEyeGazeDirectionGlobalZ & The z-direction in which the right eye of the user is looking in global coordinates of the game engine \\
        LeftEyeGazeDirectionLocalX & The x-direction in which the left eye of the user is looking, measured by the HMD\\
        LeftEyeGazeDirectionLocalY & The y-direction in which the left eye of the user is looking, measured by the HMD\\
        LeftEyeGazeDirectionLocalZ & This value is always 1, as reference for the X- and Y-value to be able to create a gaze vector.\\
        RightEyeGazeDirectionLocalX & The x-direction in which the right eye of the user is looking, measured by the HMD\\
        RightEyeGazeDirectionLocalY & The x-direction in which the right eye of the user is looking, measured by the HMD\\
        RightEyeGazeDirectionLocalZ & This value is always 1, as reference for the X- and Y-value to be able to create a gaze vector. \\
        LeftEyeGazePositionX & The global x-coordinate of the point, where the left eye is looking at. Determined by a RayCast in Unity3D.\\
        LeftEyeGazePositionY & The global y-coordinate of the point, where the left eye is looking at. Determined by a RayCast in Unity3D.\\
        LeftEyeGazePositionZ & The global z-coordinate of the point, where the left eye is looking at. Determined by a RayCast in Unity3D.\\
        RightEyeGazePositionX & The global x-coordinate of the point, where the right eye is looking at. Determined by a RayCast in Unity3D.\\
        RightEyeGazePositionY & The global y-coordinate of the point, where the right eye is looking at. Determined by a RayCast in Unity3D.\\
        RightEyeGazePositionZ & The global z-coordinate of the point, where the right eye is looking at. Determined by a RayCast in Unity3D.\\
        FocusedObjectLeftEye & The name of the object, that the left eye is looking at. Determined by a RayCast in Unity3D\\
        FocusedObjectRightEye & The name of the object, that the right eye is looking at. Determined by a RayCast in Unity3D \\
        FocusedObjectLeftEyeSphereCast & The name of the object, that the left eye is looking at. Determined by a SphereCast with a radius of 7cm in Unity3D\\
        FocusedObjectRightEyeSphereCast & The name of the object, that the right eye is looking at. Determined by a SphereCast with a radius of 7cm in Unity3D\\
        LeftEyeGazePositionXSphere & The global x-coordinate of the point, where the left eye is looking at. Determined by a SphereCast in Unity3D.\\
        LeftEyeGazePositionYSphere & The global y-coordinate of the point, where the left eye is looking at. Determined by a SphereCast in Unity3D.\\
        LeftEyeGazePositionZSphere & The global z-coordinate of the point, where the left eye is looking at. Determined by a SphereCast in Unity3D.\\
        RightEyeGazePositionXSphere & The global x-coordinate of the point, where the right eye is looking at. Determined by a SphereCast in Unity3D.\\
        RightEyeGazePositionYSphere & The global y-coordinate of the point, where the right eye is looking at. Determined by a SphereCast in Unity3D.\\
        RightEyeGazePositionZSphere & The global z-coordinate of the point, where the right eye is looking at. Determined by a SphereCast in Unity3D.\\
        PositionLeftEyeX & The x-position of the left eye in global coordinates\\
        PositionLeftEyeY & The y-position of the left eye in global coordinates\\
        PositionLeftEyeZ & The z-position of the left eye in global coordinates\\
        PositionRightEyeX & The x-position of the right eye in global coordinates\\
        PositionRightEyeY & The y-position of the right eye in global coordinates\\
        PositionRightEyeZ & The z-position of the right eye in global coordinates\\
        HeadRotationAroundX & Normalized quaternion rotation of the head around x\\
        HeadRotationAroundY & Normalized quaternion rotation of the head around y\\
        HeadRotationAroundZ & Normalized quaternion rotation of the head around z\\
        LeftHandPositionX & The x-position of the left hand in global coordinates\\
        LeftHandPositionY & The y-position of the left hand in global coordinates\\
        LeftHandPositionZ & The z-position of the left hand in global coordinates\\
        RightHandPositionX & The x-position of the right hand in global coordinates\\
        RightHandPositionY & The y-position of the right hand in global coordinates\\
        RightHandPositionZ & The z-position of the right hand in global coordinates\\
        LeftHandRotationAroundX & Normalized quaternion rotation of the left hand around x\\
        LeftHandRotationAroundY & Normalized quaternion rotation of the left hand around y\\
        LeftHandRotationAroundZ & Normalized quaternion rotation of the left hand around z\\
        RightHandRotationAroundX & Normalized quaternion rotation of the right hand around x\\
        RightHandRotationAroundY & Normalized quaternion rotation of the right hand around y\\
        RightHandRotationAroundZ & Normalized quaternion rotation of the right hand around z\\
        IsAnObjectGrabbedLeft & Boolean that indicates, whether the left hand is currently holding an object\\
        IsAnObjectGrabbedLeft & Boolean that indicates, whether the right hand is currently holding an object\\
        GrabbedObjectNameLeft & Name of the object currently held in the left hand\\
        GrabbedObjectNameRight & Name of the object currently held in the right hand\\
        LeftGrabbedObjectPositionX & The x-position of the object currently held in the left hand. NaN if no object is held.\\
        LeftGrabbedObjectPositionY & The y-position of the object currently held in the left hand. NaN if no object is held.\\
        LeftGrabbedObjectPositionZ & The z-position of the object currently held in the left hand. NaN if no object is held.\\
        RightGrabbedObjectPositionX & The x-position of the object currently held in the right hand. NaN if no object is held.\\
        RightGrabbedObjectPositionY & The y-position of the object currently held in the right hand. NaN if no object is held.\\
        RightGrabbedObjectPositionZ & The z-position of the object currently held in the right hand. NaN if no object is held.\\
        LefthandTouchesStovePlate & Boolean, that indicates whether the (virtual) left hand is currently touching the (virtual) stove plate\\
        RightHandTouchesStovePlate & Boolean, that indicates whether the (virtual) right hand is currently touching the (virtual) stove plate\\
        StoveStatus & String, indicating the current status of the electrical stove: Deactivated, Heating, Hot, Cooling\\
        WaterIsCooking & Boolean that indicates, whether the water in the kettle is boiling\\
        TeaBagInMug & Boolean that indicates, whether the tea bag is inside a cup\\
        IsWaterInCup  & Boolean that indicates, whether water is inside a cup\\
        TeaIsBrewing & Boolean that indicates, whether the tea is steeping. Only true, if water is boiling and in a cup together with the tea bag \\
        TeaIsDone & Boolean that indicates, whether the tea is done steeping and the task has been completed successfully\\
        SugarOnSpoon & Boolean that indicates, if there is currently sugar on the wooden spoon, the tool used to transport sugar \\
        SugarInCup  & Boolean that indicates, whether sugar has been added to the cup \\
    \end{tabular}
    \caption{Detailed description of the variables stored in the raw csv files}
    \label{tab:detailsCSV}
\end{table}

\begin{table}
    \centering
    \begin{tabular}{c|l}
        \textbf{Variable name} & \textbf{Description}\\
        \hline      
        HeadRotationAroundX & Euler rotation of the head around the global x-axis\\
        HeadRotationAroundY & Euler rotation of the head around the global y-axis\\
        HeadRotationAroundZ & Euler rotation of the head around the global z-axis\\
        LeftHandRotationAroundX & Euler rotation of the left hand around the global x-axis\\
        LeftHandRotationAroundY & Euler rotation of the left hand around the global y-axis\\
        LeftHandRotationAroundZ & Euler rotation of the left hand around the global z-axis\\
        RightHandRotationAroundX & Euler rotation of the right hand around the global x-axis\\
        RightHandRotationAroundY & Euler rotation of the right hand around the global y-axis\\
        RightHandRotationAroundZ & Euler rotation of the right hand around the global z-axis\\
        TeaBagInMug2 & Boolean that indicates, whether the tea bag is inside the red cup\\
        IsWaterInCup2  & Boolean that indicates, whether water is inside the red cup\\
        TeaIsBrewing2 & Boolean that indicates, whether the tea is steeping in th red cup. \\
        TeaIsDone2 & Boolean that indicates, whether the tea is done steeping in the red cup \\
        SugarInCup2  & Boolean that indicates, whether sugar has been added to the red cup \\
        RedMugPositionX	& The x-position of the red mug in global coordinates \\
        RedMugPositionY	& The y-position of the red mug in global coordinates \\
        RedMugPositionZ & The z-position of the red mug in global coordinates \\

    \end{tabular}
    \caption{Detailed description of the variables stored in the preprocessed csv files, that differ from the description of the raw csv file. Furthermore, all positions are shifted by the calibration offset}
    \label{tab:detailsCSVpreprocessed}
\end{table}

\subsection{.mat-Files} \label{sec:matAppendix}
The .mat-files contain preprocessed data. %
One .mat-file was created per participant, containing all the data from the .csv-files describes in section \ref{sec:csv}.
Each .mat-file contains four variables, which are described in Tab.~\ref{tab:matfiles}. Each variable consists of a vector that contains one entry for each trial that was performed by the participant. The variables are index-matched, i.e., the same index refers to the same trial over all four variables.   

\begin{table}[ht]
\centering
\begin{tabularx}{\textwidth}{l l X}
\toprule
Variable name & Value & Description \\
\midrule
Level & String & Names the level that was performed in each trial. Level 1, 2, 3 and 4 refer to the levels S1, S2, C1 and C2, respectively. \\

Trial & Double & Contains the order in which the trials were performed. \\

Error & String & Contains information whether an error had to be performed during the level and if so, which one. For more information on error levels see Section~\ref{sec:expprotocol}. \\

subjectData & Cell & Contains the movement data previously described in the CSV files. \\
\bottomrule
\end{tabularx}
\caption{Structure of the MAT data files}
\label{tab:matfiles}
\end{table}
\subsection{Excel file} \label{sec:xlsxAppendix}
The excel file contains participant ID, date of the experiment, self-reported demographics, previous experiences with similar tasks, detailed responses to the questionnaires, and notes taken by the experimenter during the experiments.
The questions that were answered by the participants are listed in Tab.~\ref{tab:detailsExcelQuestions}. Demographics have been asked before the experiment, questionnaires and personal impressions have been asked after the experiment.

\begin{table}
    \centering
    \begin{tabular}{l}
    \textit{Before experiments:}    \\
    \hline
    How old are you? \\
    Which sex do you identify with?\\
    Which hand do you use preferably?\\
    Do you wear contact lenses?\\
    What is your level of education (/highest degree)?\\
    How much experience do you have with PCs? How many hours do you approximately spend at a PC each week?\\
    How much experience do you have with computer games? How many hours per week do you approximately play computer games?\\
    Did you use VR before? How much experience do you have with it?\\
    Do you have experience with tea making?\\
    \\
    \textit{After experiments:}\\
    \hline
    Were there problems with the VR?\\
    Did something disturb you?\\
    What is your overall impression? \\
    How real was the experience?\\
    \end{tabular}
    \caption{Questions asked and documented in the excel file}
    \label{tab:detailsExcelQuestions}
\end{table}
The questions after the experiment were meant to identify problems with the VR and get an estimation for the immersion of the participant, i.e. the level of experienced realism. 

\subsection{Questionnaires}\label{sec:questionnairesAppendix}
During the experiment the participants were asked to fill three different questionnaires, each one twice: Once after the simple levels, and once after the more complex levels.

Caspar\cite{caspar_relationship_2015} was used to test for agency, but the ownership part of the questionnaire was not asked. Since the agency also included the realism of finger movements, but the virtual hands were displayed as spheres without fingers, this question was also removed. The resulting questionnaire can be found in Tab.~\ref{tab:Caspar}.

\begin{table}[ht]
\centering
\begin{tabularx}{\textwidth}{p{0.65\textwidth} *{7}{>{\centering\arraybackslash}X}}
\toprule
 & \multicolumn{7}{c}{Response} \\
\cmidrule(lr){2-8}
 & -3 & -2 & -1 & 0 & 1 & 2 & 3 \\
\midrule
 & \multicolumn{3}{c}{Strongly disagree} & Neutral & \multicolumn{3}{c}{Strongly agree} \\
\midrule
The robotic hand moved just like I wanted it to, as if it was obeying my will & & & & & & & \\
I felt as if I was controlling the movements of the robotic hand & & & & & & & \\
I felt as if I was causing the movement I saw & & & & & & & \\
\bottomrule
\end{tabularx}
\caption{Caspar Agency Questionnaire}
\label{tab:Caspar}
\end{table}

\begin{table}[ht]
\centering
\begin{tabularx}{\textwidth}{p{0.65\textwidth} *{5}{>{\centering\arraybackslash}X}}
\toprule
 & \multicolumn{5}{c}{Response} \\
\cmidrule(lr){2-6}
 & 1 & 2 & 3 & 4 & 5 \\
\midrule
 & Strongly disagree &  & Neutral &  & Strongly agree \\
\midrule
I think that I would like to use this system frequently & & & & & \\
I found the system unnecessarily complex & & & & & \\
I thought the system was easy to use & & & & & \\
I think that I would need the support of a technical person to use this system & & & & & \\
I found the various functions in the system were well integrated & & & & & \\
I thought there was too much inconsistency in this system & & & & & \\
I would imagine that most people would learn to use this system very quickly & & & & & \\
I found this system very cumbersome to use & & & & & \\
I felt very confident using this system & & & & & \\
I needed to learn a lot of things before I could get going with this system & & & & & \\
\bottomrule
\end{tabularx}
\caption{System Usability Scale (SUS)}
\label{tab:sus}
\end{table}

\begin{table}[ht]
\centering
\begin{tabularx}{\textwidth}{p{0.65\textwidth} *{3}{>{\centering\arraybackslash}X}}
\toprule
 & \multicolumn{3}{c}{Response} \\
\cmidrule(lr){2-4}
 & 1 & - & 21 \\
\midrule
 & Very low & & Very high \\
\midrule
How mentally demanding was the task? & \\
How physically demanding was the task? & \\
How hurried or rushed was the pace of the task? & \\
How successful were you in accomplishing what you were asked to do? & \\
How hard did you have to work to accomplish your level of performance? & \\
How insecure, discouraged, irritated, stressed, and annoyed were you? & \\
\bottomrule
\end{tabularx}
\caption{NASA Task Load Index (NASA-TLX)}
\label{tab:nasatlx}
\end{table}

\subsection{Demonstration example training details}
Tab.~\ref{tab:trainingSetsRF} describes which data were used for each of the training data sets mentioned in section \ref{sec:demonstration}. the data columns that were used are named, a description of their content can be found in Tab.~\ref{tab:detailsCSV}. The table also names the random forests in which the respective training data was used. A list of the random forests can be found in Tab.~\ref{tab:demonstrationres}.

\begin{table}[ht]
\centering
\begin{tabularx}{\textwidth}{p{0.15\textwidth} p{0.15\textwidth} *{2}{>{\arraybackslash}X}}
\toprule
Training data name & Data columns & Description & Included in random forest \\
\midrule
Focused object & FocusedObjectLeftEye & Encoder of the object looked at with the left eye & All\\
Head rotation  & HeadRotationAroundX, HeadRotationAroundY, HeadRotationAroundZ & Current head rotation around X, Y  and Z axes & Full without state, Full without eye data, Full\\
Gaze position & LeftEyeGazePositionX, LeftEyeGazePositionY, LeftEyeGazePositionZ & Coordinates where the left eye is currently looking at & Full without state, Full\\
Game state & WaterIsCooking, TeaBagInMug, IsWaterInCup, TeaIsBrewing, TeaIsDone, SugarOnSpoon, SugarInCup & Individual boolean variables, encoding whether the water is boiling, the tea bag is in the mug, there is water in the mug, the tea is currently brewing, the tea is done, there is sugar on the wooden spoon, there is sugar in the mug & Object and state, Full without eye data, Full\\

\bottomrule
\end{tabularx}
\caption{Detailed description of training data used for the random forests of the demonstration example}
\label{tab:trainingSetsRF}
\end{table}

\end{document}